\documentclass[reprint,aps,prb,twocolumn,superscriptaddress]{revtex4-2}

\usepackage[normalem]{ulem}
\usepackage{graphicx}
\usepackage{amsfonts}
\usepackage{amsmath}
\usepackage{amssymb}
\usepackage{bbm}
\usepackage{blindtext}  
\usepackage{bm}
\usepackage{braket}
\usepackage{bbold}
\usepackage{color}
\usepackage{comment}
\usepackage{hyperref}
\usepackage{latexsym}
\usepackage{multirow}
\usepackage{subfigure}
\usepackage{soul}
\usepackage{tikz}
\usepackage{tabularx}
\usepackage{upgreek}
\usepackage{verbatim}
\usepackage{xcolor}
\usepackage{verbatim}
\usepackage{todonotes}
\usepackage{booktabs}
\usepackage{multirow}

\hypersetup{
    colorlinks=true,
    linkcolor=blue,
    urlcolor=blue,
    filecolor=blue,
    citecolor=blue
    }

\usepackage{ulem}

\begin{document}

\title{Gutzwiller Projected Fermionic Neural Quantum States for Quantum Spin Liquid candidates}

\author{Fabian D\"oschl}
\affiliation{Department of Physics and Arnold Sommerfeld Center for Theoretical Physics (ASC), Ludwig-Maximilians-Universit\"at M\"unchen, Theresienstr. 37, M\"unchen D-80333, Germany}
\affiliation{Munich Center for Quantum Science and Technology, Schellingstr. 4, Munich D-80799, Germany}

\author{Francesco Conoscenti}
\affiliation{Freie Universit\"at Berlin, Dahlem Center for Complex Quantum Systems and Fachbereich Physik, Arnimallee 14, 14195 Berlin, Germany}
\affiliation{Department of Physics and Arnold Sommerfeld Center for Theoretical Physics (ASC), Ludwig-Maximilians-Universit\"at M\"unchen, Theresienstr. 37, M\"unchen D-80333, Germany}

\author{Hannah Lange}
\affiliation{Department of Physics and Arnold Sommerfeld Center for Theoretical Physics (ASC), Ludwig-Maximilians-Universit\"at M\"unchen, Theresienstr. 37, M\"unchen D-80333, Germany}
\affiliation{Munich Center for Quantum Science and Technology, Schellingstr. 4, Munich D-80799, Germany}
\affiliation{Center for Computational Quantum Physics, Flatiron Institute, 162 5th Avenue, New York, NY 10010, USA}

\author{Juan Carrasquilla}
\affiliation{Institute for Theoretical Physics, ETH Z\"urich, 8093 Z\"urich, Switzerland}

\author{Ashvin Vishwanath}
\affiliation{Department of Physics, Harvard University, Cambridge, Massachusetts 02138, USA}

\author{Clemens Kuhlenkamp}
\affiliation{Department of Physics, Harvard University, Cambridge, Massachusetts 02138, USA}

\author{Annabelle Bohrdt}
\email{a.bohrdt@lmu.de}
\affiliation{Department of Physics and Arnold Sommerfeld Center for Theoretical Physics (ASC), Ludwig-Maximilians-Universit\"at M\"unchen, Theresienstr. 37, M\"unchen D-80333, Germany}
\affiliation{Munich Center for Quantum Science and Technology, Schellingstr. 4, Munich D-80799, Germany}

%\affiliation{Arnold Sommerfeld Center for Theoretical Physics, Faculty of Physics, Ludwig-Maximilians-Universit"at M"unchen, Theresienstr. 37, 80333 Munich, Germany}

\date{\today}

\begin{abstract}
Quantum spin liquids lack conventional magnetic order, and are instead characterized by long range entanglement, emergent gauge structure and, in gapped phases, topological order. Capturing these non local properties with numerical methods remains difficult, since a low variational energy alone does not guarantee a correct representation. Here, we introduce Gutzwiller projected hidden fermion determinant states (G-HFDS) for spin $1/2$ systems. On exactly diagonalizable  $J_1$-$J_2$ square lattice Heisenberg models, the G-HFDS matches the variational energies of a vision transformer with about half the number of parameters, while learning the non-trivial sign structure more accurately and reaching a lower infidelity. It shows entanglement consistent with a volume-law scaling already at random initialization and reproduces the entanglement spectrum of the ground state with almost uniform accuracy. Finally, its quantum geometric tensor is less affected by sampling noise, which allows for weaker regularization during optimization. We apply the G-HFDS to the chiral spin liquid phase of the triangular lattice $J_1$-$J_\chi$ model. On a $9\times6$ torus, we obtain both quasi degenerate ground states and follow them under flux insertion, finding a quantized spin quantum Hall response $\sigma^s_{xy}$. Using Bennett's acceptance ratio estimator, we evaluate the entanglement of arbitrary superpositions within the ground state manifold from a single set of samples. The resulting minimally entangled states show semionic statistics, consistent with a Kalmeyer-Laughlin state. Our work paves the way for accurate large scale simulations of quantum spin liquid states and their characterization.
\end{abstract}

\maketitle

\section{Introduction}
\begin{figure}[t]
    \centering
    \includegraphics[width=0.95\columnwidth]{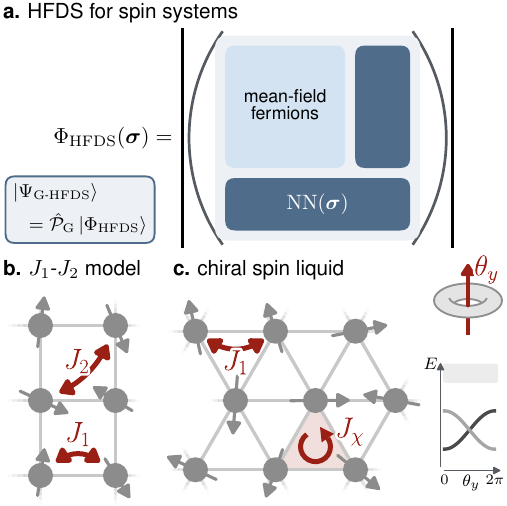}
    \caption{Hidden fermion determinant states for spin systems.
    \textbf{a.} The spin wave function is obtained by Gutzwiller projecting the HFDS,
    $|\Psi_{\mathrm{G\text{-}HFDS}}\rangle = \hat{\mathcal{P}}_{\mathrm{G}}|\Phi_{\mathrm{HFDS}}\rangle$.
    The amplitude $\Phi_{\mathrm{HFDS}}(\boldsymbol{\sigma})$ is the determinant of an augmented matrix:
    the mean-field (visible) fermion orbitals are supplemented by hidden-fermion rows and columns,
    which are produced by a neural network $\mathrm{NN}(\boldsymbol{\sigma})$ that explicitly depends on the spin configurations $\bf \sigma$.
    \textbf{b.} $J_1$-$J_2$ Heisenberg model on the square lattice, with nearest-neighbor ($J_1$)
    and next-nearest-neighbor ($J_2$) exchange.
    \textbf{c.} $J_1$-$J_\chi$ model on the triangular lattice. The chirality term with amplitude
    $J_\chi$ acts on each triangle (shaded). At $J_\chi/J_1 = 0.4$ it stabilizes a chiral spin liquid. Its topological order is probed by threading a flux $\theta_y$ through the torus,
    i.e.\ by imposing twisted boundary conditions along $y$.}
    \label{fig:hfds_models}
\end{figure}

Much of our understanding and modeling of correlated quantum matter rests on accurate many-body wavefunctions. Beyond providing variational bounds on ground-state energies, the structure encoded in such wavefunctions is crucial for developing new theories. Prominent examples are fractional quantum-Hall states and quantum spin liquids (QSLs), whose low-energy states are defined by topological properties. Capturing these properties is particularly challenging for experimentally relevant spin systems, which are often strongly frustrated and host various competing magnetic and topological orders. The crucial problem is then to \textit{correctly capture} and to \textit{probe} such properties in a numerical setting. 

One way to describe the correlation and entanglement structures of QSLs is to enlarge the spin Hilbert space to include redundant fermionic states~\cite{Wen2007}. In contrast to bosons, fermions admit particularly simple and robust mean-field states, whose projections give compact representations of correlated quantum states, such as $\mathbb{Z}_2$ and chiral spin liquids (CSLs). However, for gapless spin liquids and for phase transitions into competing orders, the plain Gutzwiller projection of a fermionic mean field state---while commonly employed---typically does not capture the correct long-wavelength physics~\cite{Ran2008,Tay2011,Anakru2025,Sarma2026}. These regimes require the inclusion of \textit{additional correlations} beyond the projected mean field state~\cite{Reatto1967}.

Neural quantum states (NQS), a variational ansatz which uses a neural network to parametrize the wave function of a quantum state, offer a flexible way to include such correlations~\cite{Carleo2017,Lange2024b}. Here, we introduce Gutzwiller projected hidden fermion determinant states (G-HFDS), originally proposed in Ref.~\cite{Lange2024f} for doped quantum magnets, to study spin-$1/2$ systems, see Fig.~\ref{fig:hfds_models}a and Sec.~\ref{II}. With additional hidden fermionic degrees of freedom that are parametrized by a neural network, this approach extends existing projected mean-field constructions. We benchmark G-HFDS on the paradigmatic $J_1$-$J_2$ Heisenberg model on the square lattice, see Fig.~\ref{fig:hfds_models}b and Sec.~\ref{sec:J1J2}, and compare to an existing vision-transformer (ViT) architecture taken from~\cite{Rende2024b}. We then apply the G-HFDS to the CSL phase of the triangular lattice $J_1$-$J_2$-$J_\chi$ model, see Fig.~\ref{fig:hfds_models}c and Sec.~\ref{sec:CSL}. There, we demonstrate the extraction of spin-responses, the ground-state manifold, and the entanglement of superpositions, which together provide concrete signatures of topological order.\\

\section{Fermionic Ansätze for Frustrated Magnets}
\label{II}
QSLs  are characterized by long-range entanglement, an emergent gauge structure, and fractionalized excitations. This generally leads to nontrivial sign structures, which  makes their numerical study difficult. This is similar to fermionic systems, where the fermionic antisymmetry also leads to a non-trivial sign structure. In this context, significant progress has recently been made in developing determinant- or Pfaffian-based neural quantum states for fermionic systems~\cite{Lange2024b,rende2026superconductivitytthubbardmodel,roth2025superconductivitytwodimensionalhubbardmodel}.
For QSLs, a particular useful starting point are Gutzwiller projected fermionic parton states~\cite{Wen2007,Lange2024f}, in which the fermionic ansatz supplies a nontrivial sign structure by construction, which can simplify the optimization significantly. Below, we motivate this construction and show how it can be extended with neural networks beyond these projected mean-field states.

To see why this construction is useful, we consider spin models to arise as Mott-insulators of spinful fermions, such as the anti-ferromagnet in the half-filled Fermi Hubbard model. There, spin-1/2 operators are composed of fermions and given by
\begin{equation}
    \mathbf{S}_i = \frac{1}{2} \sum_{\alpha,\beta} c_{i\alpha}^\dagger \vec{\sigma}_{\alpha\beta} c_{i\beta},
    \label{eq:spin-operators}
\end{equation}
with $\vec{\sigma} = (\sigma^x, \sigma^y, \sigma^z)$ the vector of Pauli matrices. In the Mott regime, the leading spin interactions are obtained from a second-order Schrieffer Wolff transformation,
\begin{equation}
\label{II:EQ1}
    H_{\mathrm{eff}} = -\frac{2t^2}{U} \sum_{\langle i,j \rangle, \alpha, \beta} \mathcal{P}_G \left( c_{i\alpha}^\dagger c_{j\alpha} c_{j\beta}^\dagger c_{i\beta} \right) \mathcal{P}_G,
\end{equation}
where the projector $\mathcal{P}_G = \prod_i (1-\hat{n}_{i\uparrow}\hat{n}_{i\downarrow})$ enforces
\begin{equation}
    1 = \hat{n}_{i\uparrow} + \hat{n}_{i\downarrow}, \quad \forall i
    \label{eq:gauss-law}
\end{equation}
which prevents charge excitations. Once the Hilbert space is projected into the spin sector, the effective Hamiltonian can be rewritten as a spin model
\begin{equation}
    H_{\mathrm{eff}} = J \sum_{\langle i,j \rangle} \left( \mathbf{S}_i \cdot \mathbf{S}_j - \frac{1}{4} \right),
\end{equation}
where $J= 4t^2/U$. In this projected limit, fermions are no longer physical and the representation Eq.~\eqref{eq:spin-operators} can be viewed as a redundant gauge theory description of a bosonic model, with Eq.~\eqref{eq:gauss-law} acting as a gauge constraint.
This fermionic origin of spin models is widely made use of in variational Monte Carlo (VMC) simulations. There, a spin wave function is constructed by Gutzwiller projecting a fermionic mean field state $|\Phi_{\mathrm{MF}}\rangle$,
\begin{equation}      |\Psi_{\mathrm{spin}}\rangle =
    \mathcal P_G|\Phi_{\mathrm{MF}}\rangle.
    \label{eq:projected-parton}
\end{equation}
 Although the underlying fermionic state has a simple mean-field form, the Gutzwiller projection  can already capture the right short distance physics, leading to good variational energies~\cite{Lange2024f, Nomura2017,Ferrari_2019} often without further optimization~\cite{Gros1989,Gutz_RVB2006,Becca2017}. 
The choice of mean field Hamiltonian can access a range of competing candidate states, such as the $U(1)$ Dirac spin liquids~\cite{Affleck1988,Nomura2021a} and $\mathbb Z_2$ spin liquids~\cite{Wen2002,Hu2013,Ferrari2020} which have been proposed for the $J_1$-$J_2$ model at its most frustrated point. 

Recent progress in fermionic neural quantum states provides a route to extending these projected states beyond their mean-field parametrization~\cite{Moreno2022,Chen2025c,rende2026superconductivitytthubbardmodel}. In the hidden fermion determinant and Pfaffian states, the fermionic representation is enlarged by additional auxiliary \emph{hidden} fermions with no direct physical counterpart. This configuration dependence of the hidden fermions can describe correlations beyond those accessible to the pure projected variant. Combining this construction with Gutzwiller projection yields the Gutzwiller projected hidden fermion determinant state (G-HFDS)~\cite{Lange2024f}.
The projected mean-field state can be encoded directly as an initial state of the fermionic ansatz. This can provide accurate initial variational energies, while introducing an inductive bias through the chosen orbital, flux, or pairing structure. Since this choice can influence the outcome of the optimization, the initialization can be chosen deliberately.

\section{Comparing G-HFDS and ViT in the frustrated regime}\label{sec:J1J2}
\label{Sec1}
The interplay of non-trivial sign and amplitude structures, arising for example in frustrated spin systems, can render a quantum many-body state of interest challenging to learn due to the complex optimization landscape~\cite{Westerhout2020,Bukov2021,Lange2024d}. The sign structure of a quantum state can furthermore be intricately tied to the entanglement properties of the wave function~\cite{Grover2014}. 

\subsection{\texorpdfstring{$J_1$-$J_2$}{J1-J2} Heisenberg Hamiltonian}

We consider the spin-$\tfrac{1}{2}$ Heisenberg Hamiltonian with nearest-neighbor and next-nearest-neighbor couplings
\begin{equation}
H = J_1 \sum_{\langle i,j \rangle} \mathbf{S}_i \cdot \mathbf{S}_j + J_2 \sum_{\langle \!\langle i,j \rangle \!\rangle} \mathbf{S}_i \cdot \mathbf{S}_j,
\label{Ham}
\end{equation}
The lattice geometry and the competition between $J_1$ and $J_2$ introduce frustration in the system. The nature of the ground state in the maximally frustrated $J_1$-$J_2$ Heisenberg model remains a subject of debate, with conflicting numerical evidence regarding the gapped or gapless character of the intermediate nonmagnetic phase~\cite{Li2012, Jiang2012,Hu2013, Wang2013, Chen2024,Gong2014,Morita2015}. The long standing challenge of determining its ground state has made this model an important benchmark for newly developed neural quantum state methods~\cite{Lange2024b,Choo2019, Nomura2021a, Szabo_Roth_2023, Chen2024, Rende2024a, Viteritti2023b, Wu2023d}. 
In the following, we use this model to benchmark the performance of the G-HFDS ansatz compared to the established vision Transformer~\cite{Viteritti2023b}, in terms of energy accuracy, fidelity, efficiency in variational parameters, entanglement and optimization properties.

\subsection{Energies and Overlap metrics}
\label{IVA}

The frustrated regime of the $J_1$-$J_2$ model, where the Marshall rule governing the sign structure of the Heisenberg model no longer holds, poses an ideal testbed to systematically compare the performance of the different proposed network architectures and their optimization behavior. 
We benchmark the two architectures on a $4\times4$ cluster, for which exact diagonalization provides the reference ground state $\ket{\psi_0}$ and energy $E_0$. 

\begin{figure}[t!]
  \centering
  \begin{minipage}[b]{1\linewidth}
    \centering
    \includegraphics{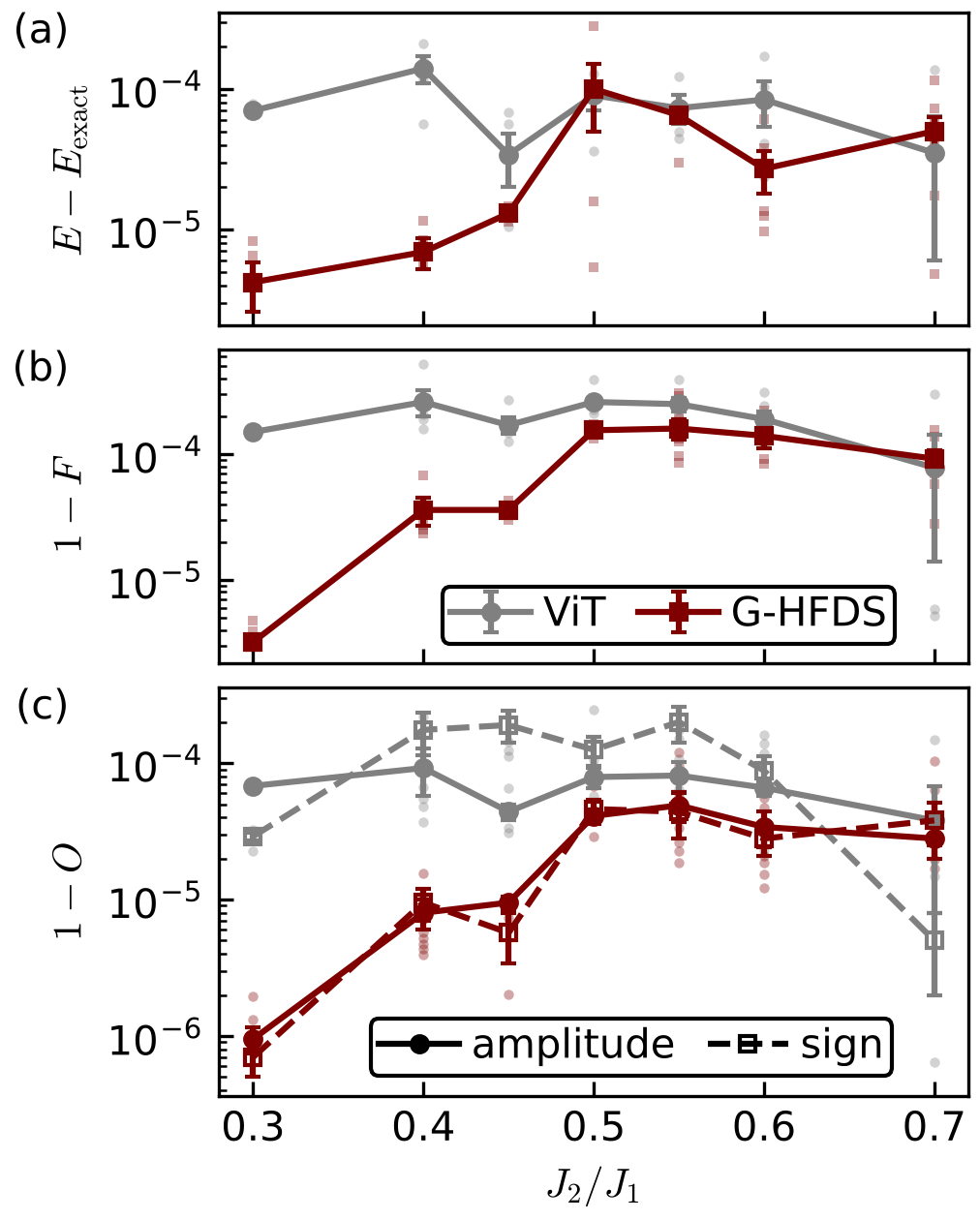}
  \end{minipage}
  \caption{a) Energy error $E-E_\mathrm{exact}$ and b) infidelity $1-F$ and c) overlap Error on a $4\times4$ cluster as a function of $J_2/J_1$ for the ViT ($9540$ real parameters) and the G-HFDS ($2276$ complex parameters). The data points and the error bars represent respectively the mean and the variance of multiple independent runs, shown as shaded points. Both metrics, Energy Error and Infidelity, are smallest in the weakly frustrated limits and largest around $J_2/J_1 = 0.5$. Despite similar energy errors at $J_2/J_1=0.5$, the G-HFDS reaches a lower infidelity than the ViT. The error in the amplitude and the signs shows that the G-HFDS learned both with comparable precision, while the ViT learns the amplitude better than the phase in the most frustrated regime.
 }
\label{fig:energy_fidelity}
\end{figure}

Fig.~\ref{fig:energy_fidelity} reports the energy
error $E-E_\mathrm{exact}$ and the infidelity $1-F$, with
\begin{equation}
    F = \frac{|\bra{\psi_0} \psi_\mathrm{NQS}\rangle|^2}{\bra{\psi_0} \psi_{0}\rangle \bra{\psi_\mathrm{NQS}} \psi_\mathrm{NQS}\rangle}
\end{equation}
as functions of $J_2/J_1$ for the ViT and the G-HFDS. As frustration increases closer to $J_2/J_1=0.5$, the landscape in which the sign structure must be learned becomes rugged~\cite{Bukov2021}, which makes optimization difficult. This can be seen in our results. The energy error and the infidelity share the same qualitative dependence on frustration: they are smallest in the weakly frustrated and ordered limits and rise to a maximum inside the frustrated window $0.4\lesssim J_2/J_1\lesssim 0.6$.

The number of variational parameters of the two models was deliberately chosen so that their variational energies coincide in the most frustrated region: at $J_2/J_1=0.5$ and
$0.55$ the relative energy errors of the ViT and the G-HFDS overlap within their error bars (at the few$\,\times10^{-4}$ level). Reaching this common accuracy, however, requires roughly two times as many parameters in the ViT ($9540$ real parameters) as in the G-HFDS ($2276$ complex parameters).

Crucially, equal energy does not imply equal quality of the wave function:  At $J_2/J_1=0.5$ the G-HFDS infidelity is about a factor of two below that of the ViT, although the two models have comparable relative energy errors at this point. This decoupling of energy and fidelity reflects the fact that a state can lie very close in energy while still misrepresenting the sign and amplitude structure that the overlap resolves. The fact that G-HFDS attains a more faithful ground state at equal energy and with far fewer parameters indicates that the combination of Gutzwiller projection and determinantal structure can encode more of the physical features of the target state, rather than just fitting its energy. 

To identify the origin of this fidelity gap, we decompose the wave-function overlap into an amplitude and a sign contribution. Writing the coefficients of the state as $\psi(\sigma)=s(\sigma)\,|\psi(\sigma)|$ with $s(\sigma)=\pm1$, the amplitude overlap compares the moduli, while the sign overlap compares the sign structure, weighted by the exact probability,
\begin{equation}
  O_{\rm amp}=\frac{\sum_\sigma |\psi_\theta(\sigma)|\,|\psi_0(\sigma)|}
  {\sqrt{\sum_\sigma|\psi_\theta(\sigma)|^2}\,\sqrt{\sum_\sigma|\psi_0(\sigma)|^2}},
  \label{eq:Oamp}
\end{equation}
\begin{equation}
  O_{\rm sign}=\sum_\sigma \frac{|\psi_0(\sigma)|^2}{\sum_{\sigma'}|\psi_0(\sigma')|^2}\,
  s_\theta(\sigma)\,s_0(\sigma).
  \label{eq:Osign}
\end{equation}
Fig.~\ref{fig:energy_fidelity} shows $1-O_{\rm amp}$ and $1-O_{\rm sign}$ for both architectures and demonstrates that they behave differently. For the G-HFDS the amplitude and sign
curves nearly coincide throughout the frustrated window: signs and
amplitudes are learned to a comparable level of precision, both
remaining on the order of $1-O\simeq10^{-5}$--$10^{-4}$. The determinant
provides an efficient mechanism to change the sign structure. For the ViT, by
contrast, the sign overlap error lies systematically above the amplitude
overlap error across $0.4\lesssim J_2/J_1\lesssim 0.6$, by a factor of two
to three: the attention mechanism reproduces the amplitude profile accurately but resolves the sign structure less well precisely where
frustration is strongest. Consistently, in the frustrated window the G-HFDS sign overlap is markedly better than that of the ViT, despite the
HFDS using a fraction of the parameters.

This decomposition explains the fidelity result of Fig.~\ref{fig:energy_fidelity}~(b): the larger ViT infidelity at
$J_2/J_1=0.5$, at energy comparable to the G-HFDS, is accompanied by a pronounced increase in the sign-overlap error relative to the amplitude-overlap error. Away from the
frustrated regime, the sign error of the ViT drops, indicating a potentially simpler sign structure in the weakly frustrated stripe regime. Overall, with the small parameter count and for the small lattice size considered,
the G-HFDS represents amplitude and sign with balanced, high precision in the maximally frustrated regime, whereas the fidelity of the state learned by the ViT with the true ground state is more strongly limited by the sign structure.

\subsection{Entanglement analysis}
The representational capacity of NQS to capture volume-law entanglement is architecture dependent: In autoregressive architectures it is sensitive to the output normalization~\cite{Jreissaty2025}, while for feed-forward models it scales linearly with the number of activation functions~\cite{Paul2025}. In this context, the determinant in hidden-fermion and neural backflow states serves as an inherently multi-body, non-linear activation that couples all degrees of freedom simultaneously without high-order Taylor suppression~\cite{Doschl2025}. Physically, a Slater determinant with a finite Fermi surface already exhibits an anomalously large entanglement entropy that scales with $L\log L$~\cite{Swingle2010}. In addition, random free-fermion states have volume-law entanglement which persists after Gutzwiller projection onto the spin-Hilbert space. The favorable entanglement behavior of determinant constructions has been observed empirically in neural quantum states in the efficient representation of volume-law entangled ground states~\cite{Passetti2023,Denis2025,GauvinNdiaye2023}. 
Building on this framework, we here assess the entanglement capacity of the G-HFDS and ViT architectures, analyzing their R\'enyi-2 entropy scaling at random initialization~\cite{Jreissaty2025}, which probes the typical entanglement behavior of each ansatz. We further analyze the entanglement behavior by investigating the entanglement spectrum of the optimized states, which tests how faithfully each architecture reproduces the Schmidt decomposition of the exact ground state.

\subsubsection{Entanglement Entropy scaling}
\label{sec:volume_law}

In order to assess the typical entanglement behavior of the two architectures, we compute the second-order R\'enyi entropy 
\begin{equation}
    S_2(A)=-\ln\mathrm{Tr}(\hat\rho_A^2)
\end{equation} 
at random parameter initialization, using the replica estimator evaluated across two independent copies of the state~\cite{Hastings2010},
\begin{equation}
    \mathrm{Tr}(\hat\rho_A^2)=\langle \mathrm{SWAP}_A\rangle.
\end{equation}
We repeat this procedure to assess the networks’ capabilities and investigate a possible relationship between the magnitude of the initial weights and the entanglement of the resulting state.

\begin{figure}[t!]
  \centering
  \includegraphics[width=0.99\linewidth]{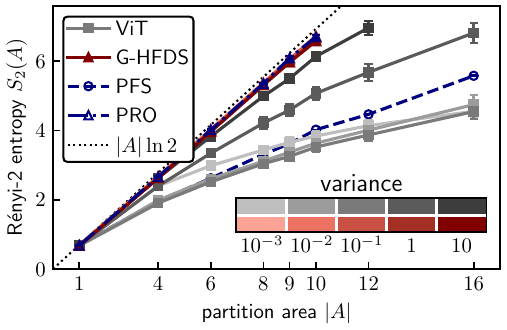}
  \caption{Second-order R\'enyi entropy $S_2(A)$ at random initialization for the ViT and the G-HFDS, as a function of the partition area, under different initialization variances. The total magnetization is set to $S^\mathrm{tot}_z = 0$. The projected Hidden fermion determinant state uses $50\,628$ real parameters, where $\sim20\,000$ parameters are orbitals. The ViT is restricted to $50\,890$ real parameters. The blue lines show the pure Gutzwiller projected fermi surface (PFS) and Gutzwiller projected random orbitals (PRO).}
  \label{fig:S2_scaling}
\end{figure}
In Fig.~\ref{fig:S2_scaling}, the R\'enyi-2 entropy at random initialization is shown as a function of the area $|A|$ of a subsystem of the $10\times10$ lattice, averaged over 10 initializations. Although the two models have almost the same number of parameters ($50\,628$ real parameters for the G-HFDS, $50\,890$ for the ViT), the G-HFDS is more strongly entangled than the ViT for every variance and every subsystem with $|A|\ge6$. The G-HFDS exhibits entanglement consistent with volume-law scaling for all variances, similar to Gutzwiller projected random orbitals (PRO). Note that the variance acts on the G-HFDS through its nonlinear hidden-fermion network, as the determinant itself is scale invariant. The neural network part holds about $30\,000$ of the parameters.
The ViT, by contrast, remains sub-volume. For small initial weights ($\sigma \leq 10^{-1}$) the ViT scales slower than a Gutzwiller projected Fermi sea (PFS). Larger initial weights ($\sigma \geq 1$) capture almost maximal entanglement but drop off at larger partition areas. For randomly initialized parameters this indicates that the fermionic determinant structure endows the G-HFDS with a genuinely volume-law structure, whereas the attention-based ViT stays entanglement-constrained. 

We would like to point out that the statistical error of the entanglement $S_2$ scales exponentially. Already to resolve $S_2 \approx 8$ one needs more than one million samples, assuming a typical standard deviation of $\mathcal O(0.1)$ in the swap operator.

\subsubsection{Entanglement spectrum}
\label{sec:ent_spectrum}
A finer probe of the quantum correlations encoded in the variational state is
the full entanglement spectrum~\cite{Li2008}. For a bipartition of the system into regions $A$ and $B$, let $\lambda_i$ denote the eigenvalues of the reduced density matrix $\hat\rho_A = \mathrm{Tr}_B\,|\psi\rangle\langle\psi|$, i.e. the squared Schmidt coefficients, ordered by decreasing weight. The entanglement spectrum is conventionally defined through the entanglement pseudo-energies $\xi_i = -\ln\lambda_i$; here we show the eigenvalues $\lambda_i = e^{-\xi_i}$ directly. The second R\'enyi entropy considered above reads
\begin{equation}
    S_2(A) = -\ln \mathrm{Tr}\,\hat\rho_A^2 = -\ln \sum_i \lambda_i^2,
\end{equation}
and therefore compresses the whole spectrum into a single number dominated by its largest eigenvalues.

\begin{figure}[t!]
  \centering
  \includegraphics[width=1\linewidth]{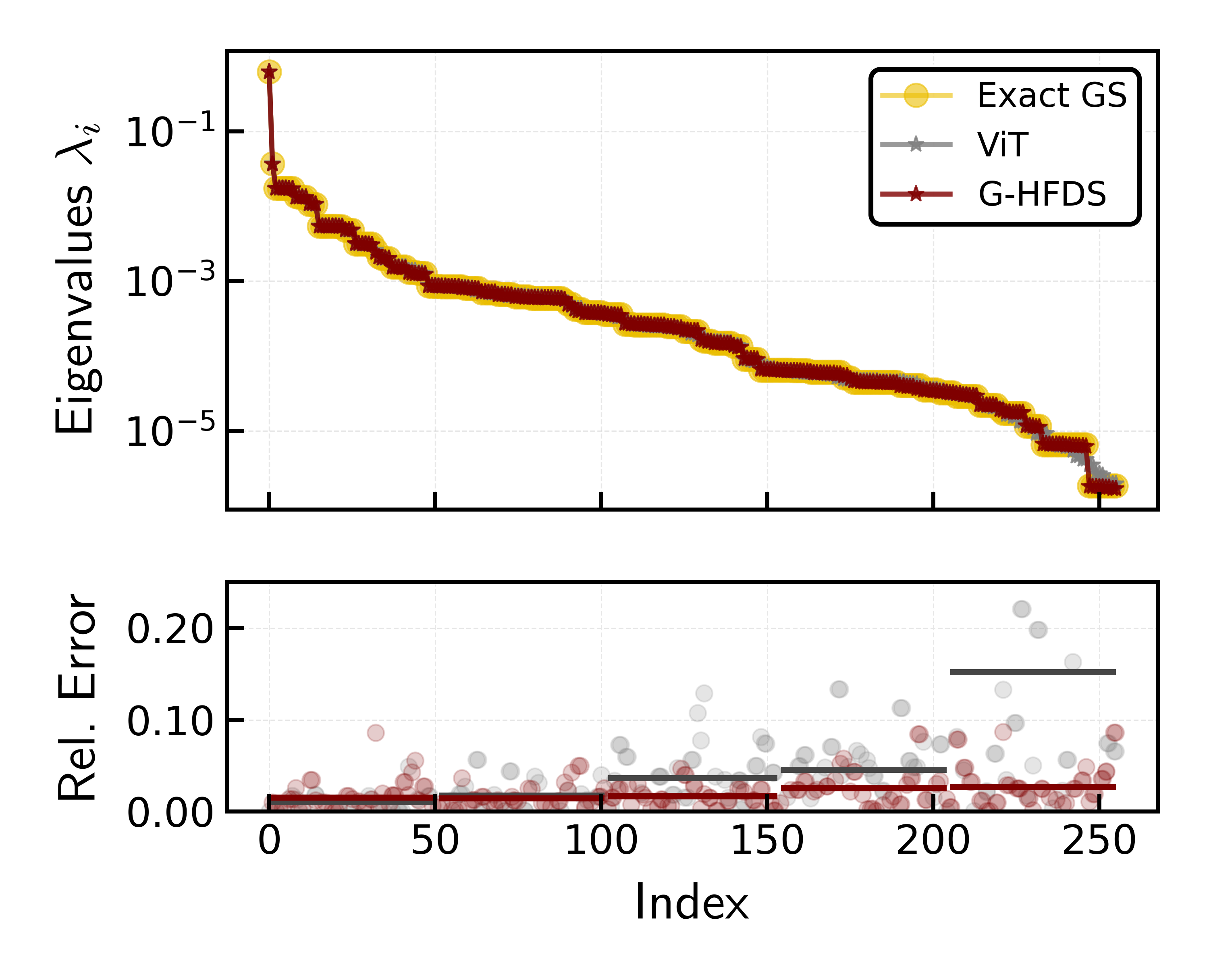}
  \caption{Entanglement spectrum of the optimized ViT and G-HFDS compared to
  the exact ground state for a $4\times4$ lattice at $J_2/J_1=0.5$.
  \emph{Top:} Schmidt eigenvalues $\lambda_i$ (log scale) versus index,
  ordered by decreasing weight; the spectrum forms a staircase of nearly
  degenerate plateaus. \emph{Bottom:} per-eigenvalue relative difference
  with respect to the exact spectrum; horizontal bars give the sector
  averages for the ViT (grey) and the G-HFDS (red). The ViT is marginally
  more accurate on the leading eigenvalues but its error grows toward the
  low-weight tail, whereas the G-HFDS error remains nearly constant across
  the whole spectrum. This analysis compares runs in Fig.~\ref{fig:energy_fidelity} at $J_2/J_1=0.5$.}
  \label{fig:ent_spectrum}
\end{figure}

In the following, we consider a bipartition of the optimized state at $J_2/J_1=0.5$ for the tractable $4\times4$ cluster.
Fig.~\ref{fig:ent_spectrum} compares the entanglement spectrum of the optimized ViT and G-HFDS with that of the exact ground state (top), together with the per-eigenvalue relative difference $|\lambda_i^{\rm NQS}-\lambda_i^{\rm exact}|/\lambda_i^{\rm exact}$, grouped into index sectors (bottom).

The exact spectrum is not smooth but organized into a sequence of plateaus. These degeneracies are a direct consequence of the symmetries of the ground state: the SU(2) spin-rotation invariance of the Heisenberg Hamiltonian and the point-group symmetries of the lattice organize the Schmidt values into degenerate multiplets, while conservation of the subsystem magnetization blocks the spectrum into symmetry sectors. 

Both architectures reconstruct the spectrum accurately over its dominant
part. The largest eigenvalues, which carry most of the entanglement weight, are reproduced by the ViT and the G-HFDS essentially on top of the exact values, consistent with the high global fidelities of
Sec.~\ref{IVA}. In this leading sector, the ViT is slightly more accurate than the G-HFDS, attaining a lower relative difference for the first, most prominent eigenvalues.

A clear hierarchy emerges, however, on moving into the tail of low-weight eigenvalues. The relative error of the ViT grows monotonically with the index, rising from $\sim\!1\%$ in the leading sector to $\sim\!15\%$ for the smallest eigenvalues. The G-HFDS, by contrast, maintains an almost constant relative error of a few percent across the entire spectrum, from the dominant eigenvalues down to the deep tail. The fermionic determinant structure here resolves the low-probability, weakly weighted Schmidt components with a precision that the ViT loses progressively as the eigenvalues shrink. The G-HFDS captures the fine structure of the subleading components better than the ViT, although both achieve comparable energies.

\subsection{The training: Quantum Geometric Tensor}
Given the log-derivative of the wave function with respect to the variational parameters,
\begin{equation}
O_k(\sigma) = \frac{\partial \ln \psi_\theta(\sigma)}{\partial \theta_k},
\end{equation}
the quantum geometric tensor (QGT), or S-matrix, is defined as~\cite{PhysRevLett.80.4558,Stokes_2020}
\begin{equation}
S_{kl} = \langle O_k^* O_l \rangle_\theta - \langle O_k^* \rangle_\theta \langle O_l \rangle_\theta.
\end{equation}

The QGT acts as a metric on the variational manifold: to second order in $\delta\theta$, the squared Fubini--Study distance between the neighboring states $\ket{\psi_\theta}$ and $\ket{\psi_{\theta + \delta\theta}}$ is
$\sum_{k, l} \delta\theta_k^* S_{k l} \delta\theta_l$. Preconditioning the energy gradient by
$S^{-1}$ yields the SR update. This selects the update that decreases the energy most for a fixed Fubini--Study distance, rather than for a fixed Euclidean
distance $|\delta\theta|$~\cite{PhysRevLett.80.4558}. To first order in the step size,
this update is equivalent to imaginary-time evolution projected onto the variational manifold.

Large eigenvalues of $S$ identify ``stiff" directions in parameter space, along which a small $\delta \theta$ produces a large change in the quantum state; small eigenvalues identify ``sloppy" directions, along which the state is comparatively insensitive to $\delta \theta$. Preconditioning the energy gradient by $S^{-1}$ rescales each direction inversely to its stiffness, so that stiff directions — which would otherwise dominate and destabilize a plain gradient step — are damped, while sloppy directions are amplified. This equalizes the effective step size across the manifold and stabilizes convergence toward the ground state.

In high-dimensional parameter spaces, the QGT is frequently ill-conditioned, necessitating regularization techniques such as diagonal shifts to stabilize the inversion process and prevent non-physical divergences in the variational parameters~\cite{Donatella2023}. Despite such safeguards, the lack of a clear separation between physical eigenvalues and numerical noise remains a significant challenge for stable optimization.
\begin{figure}[t!]
    \centering
    \includegraphics[width=\linewidth]{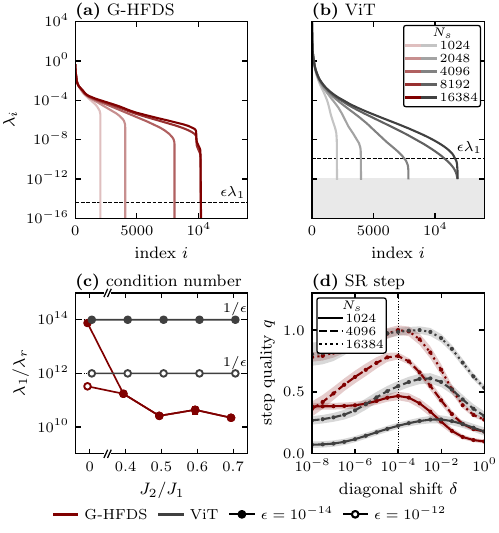}
  \caption{Analysis of the quantum geometric tensor of the G-HFDS (6764 complex parameters) and the ViT (13620 real parameters), each trained for 1000 epochs on a $6\times 6$ $J_1$-$J_2$ model. (a) and (b) show the eigenvalue spectrum for various sample sizes. Numerical accuracy limits the evaluation of eigenvalues below $\lambda_{\rm min}/\lambda_1 \approx 10^{-16}$. This region is greyed out in (b). (c) displays the difference in the condition number ($N_s = 8192$) and (d) the quality of the SR step for different diagonal shifts averaged over 8 sets each. (a), (b), and (d) use $J_2/J_1 = 0.5$ and $\epsilon = 10^{-14}$.}
  \label{fig:qgt_diagnostics}
\end{figure}
In Fig. \ref{fig:qgt_diagnostics} we analyze the QGT properties of the G-HFDS (6764 complex parameters) and the ViT (13620 real parameters) after a training of 1000 epochs. Fig. \ref{fig:qgt_diagnostics}~(a) and~(b) show the eigenvalue spectrum of the QGT for various sample sizes. The maximum eigenvalue of the G-HFDS $\mathcal{O}(1)$ is significantly lower than the one from the ViT $\mathcal{O}(10^4)$. Furthermore, the eigenvalue spectrum relative to the largest eigenvalue $\lambda_1$ of the ViT decays significantly faster than the one from the G-HFDS. We also observe an abrupt stop in the spectrum for the G-HFDS, compared to a continuous transition to the cut off $\epsilon \lambda_1$, with  $\epsilon$ typically set to $10^{-14}$. Furthermore, both panels show that the decay of the eigenvalues varies with the number of samples. While the eigenvalues of the G-HFDS's QGT converge fast with the number of samples, the decay of the ViT spectrum changes heavily with the number of samples. Note that both QGTs are bound by the number of parameters and the number of distinct samples $\mathrm{rank(QGT)} \leq \min(N_p, 2N_s)$, which explains the cut off around $2N_s$. Only the drop around index $i \gtrsim 10^4$ can be traced back to the architecture.

Next, we investigate the condition number of a QGT sampled from $N_s = 8192$ samples. A large condition number $\lambda_1 / \lambda_{\rm min}$ of the QGT indicates eigenvalues spanning very different scales and thus a potential sensitivity to error and noise. In practice, the condition number is calculated as the ratio $\lambda_{1} /\lambda_{r}$, where $\lambda_r$ is the smallest eigenvalue above $\epsilon\lambda_\mathrm{max}$. Fig.~\ref{fig:qgt_diagnostics} (c) shows the condition number of the QGT spectrum evaluated with $N_s = 8192$ for several parameter regimes. While the G-HFDS is below $1/\epsilon = 10^{14}$, the full rank of the ViT transformer is always cut off by the threshold $\epsilon$. Therefore, we can assume that the plateauing spectrum of the G-HFDS and the fast decaying spectrum of the ViT are hallmarks of the corresponding architectures.

In Fig.~\ref{fig:qgt_diagnostics} (a) and (b), we observe that the QGT eigenvalues of the G-HFDS converge significantly faster to their true value than the ones from the ViT. This indicates that the ViT is, for a given number of samples $N_s$, more sensitive to finite sample noise and needs stronger regularization, i.e. has to discard more directions of the QGT. To test this, we evaluate SR steps on independent samples. We draw two independent sets, A and B, of 16384 samples each. From $N_s$ samples of set B we compute the SR step
\begin{equation}
    \delta\theta_{N_s}(\delta) = \left(S_B + \delta\,\mathbb{1}\right)^{-1} F_B ,
\end{equation}
where the QGT $S_B$ and the force $F_B$, with $F_B = \mathrm{Re}\left[\langle O_B^* E_\mathrm{loc}\rangle - \langle O_B^*\rangle\langle E_\mathrm{loc}\rangle\right]$ and $O_B = \partial_{\theta_B}\ln\psi_\theta$, are estimated from these $N_s$ samples. Each step is then judged with $F_A$ and $S_A$ estimated from all samples of set A,
\begin{equation}
    \gamma(\delta\theta) = \frac{2\,F_A\cdot\delta\theta}{\sqrt{\delta\theta^{T} S_A\,\delta\theta}} .
\end{equation}
Since $\partial_{\theta_B} E = 2F_B$, the numerator is the first-order energy decrease of the update $\theta \to \theta - \eta\,\delta\theta$. The denominator is the linearized Fubini-Study distance by which the update changes the state, $d_\mathrm{FS} = \eta\,(\delta\theta^{T} S\,\delta\theta)^{1/2} + \mathcal{O}(\eta^2)$. Hence $\gamma$ is the energy decrease per unit change of the state. For exact $F$ and $S$, $\gamma$ is maximal for $\delta\theta \propto S^{-1}F$, since SR is steepest descent in the Fubini-Study metric. Note that using two independent sets A and B is crucial to detect the noise in the samples. A similar validation on independent samples was used for time-dependent VMC in~\cite{Hofmann_2022}.
In practice, we define the quality of a step relative to the best step we can construct averaged over $N_\mathrm{set}$ sets $B_k$,
\begin{equation}
    q_k(\delta) = \frac{\gamma\big(\delta\theta^{(k)}_{N_s}(\delta)\big)}{\gamma^*} , \qquad
    \gamma^* = \max_{\delta}\,\frac{1}{N_\mathrm{set}}\sum_{k=1}^{N_\mathrm{set}}\gamma\big(\delta\theta^{(k)}_{N_s}(\delta)\big),
\end{equation}
where $\delta\theta^{(k)}_{N_s}(\delta)$ is the SR step computed from $N_s$ samples.

The results are shown in Fig.~\ref{fig:qgt_diagnostics} (d). There we show the mean of $q_k$ over the eight sets $B_k$. Both show a significant improvement of the step quality with the number of samples, however the two models respond differently to the diagonal shift $\delta$. The step quality $q$ of the G-HFDS peaks for all sample sizes $N_s$ at the same diagonal shift $\delta \approx 10^{-4}$. But even significantly weaker regularization ($\delta \approx 10^{-8}$) the step from $N_s = 1024$ retains almost all of its step quality. The ViT, in contrast, degrades strongly for small diagonal shifts and the optimal shift of the ViT grows as $N_s$ decreases, from about $10^{-3}$ ($N_s = 16384$) to $3\times10^{-3}$ ($N_s = 4096$) and $10^{-2}$ ($N_s = 1024$). For $N_s = 1024$ and $N_s = 4096$  samples, the G-HFDS reaches a higher maximum than the ViT. Both $\gamma^\star$ are on the order of $\mathcal{O}=10^{-2}$. 

These results quantify what the faster convergence of the G-HFDS spectrum in Fig.~\ref{fig:qgt_diagnostics}(a) and (b) means for the optimization. The G-HFDS can deal better with weak regularization even for small $N_s$, and therefore has access to more directions of the QGT. In other words, the QGT and force estimated from few samples carry more accurate information, which leads to better updates.

\section{Application to Chiral Spin Liquids}
\label{sec:CSL}
Quantum spin liquids are challenging both to approximate numerically and to identify. Lacking a local order parameter, a QSL can only be identified through a combination of complementary probes. In addition to these challenges, QSLs are often fragile and compete with other, more conventional, ordered phases. A particularly interesting class of frustrated spins states are chiral-spin liquids, characterized by chiral topological order~\cite{Kalmeyer_1987}. 
Their chiral nature requires broken time reversal symmetry (TRS), which can be achieved either spontaneously or explicitly. On the triangular lattice, adding chiral terms beyond the usual nearest neighbor and next-nearest neighbor exchange couplings ($J_1$ and $J_2$) favors chiral spin correlations. The paradigmatic $J_1$-$J_2$-$J_\chi$ Heisenberg Hamiltonian reads
\begin{equation}
\begin{split}
    H = J_1 \sum_{\langle i,j \rangle} \mathbf{S}_i \cdot \mathbf{S}_j + J_2 \sum_{\langle\! \langle i,j \rangle \!\rangle} \mathbf{S}_i \cdot \mathbf{S}_j \\+ J_\chi \sum_{i,j,k \in \Delta} \mathbf{S}_i \cdot(\mathbf{S}_j \times \mathbf{S}_k),
\end{split}
\end{equation}
where $J_\chi$ captures the strength of the scalar spin chirality term and each elementary triangle is counted once. Numerical studies have indicated that intermediate values of $J_\chi$ can stabilize a chiral spin liquid regime~\cite{Sen_1995,Motrunich2006,Wietek_2017,Gong2017,Kuhlenkamp_2024}. 
Along the $J_2=0$ axis, increasing $J_\chi/J_1$ drives the system from the conventional $120^\circ$ N\'eel state through a CSL and eventually into a tetrahedral phase. There has been numerical evidence that the CSL found in this system is related to the Kalmeyer-Laughlin state, which is the spin analogue of the bosonic $\nu =1/2$ Laughlin state~\cite{Kalmeyer_1987}. This state has defining properties such as a twofold, in the thermodynamic limit, quasi degenerate ground state manifold and semionic excitations.

In the following, we use the Gutzwiller projected HFDS to investigate the $J_1$-$J_\chi$ model at $J_\chi/J_1 = 0.4$. Specifically, we determine its topological ground state properties by twisting the boundary conditions and compare the results to the properties of the Kalmeyer-Laughlin state.

\subsection{Physical properties}
\label{sec:result}

On the torus we expect the $J_1$-$J_\chi$ model in the CSL phases to have two quasi degenerate ground states~\cite{Wietek_2017,Hu_2016,Gong2017}, corresponding to the topological sectors of the Kalmeyer-Laughlin states~\cite{Kalmeyer_1987,Wen_1989}. Under flux insertion they form a band, separated from the rest of the spectrum, within which threading $2\pi$ flux exchanges the two sectors. A twist $\theta_y$ along $y$ pumps spin along $x$. We track the pumped spin through the phase of $\langle W_x\rangle$, with $W_x=\exp\left(i\frac{2\pi}{N_x}\sum_u x_u(n_{u\uparrow}-n_{u\downarrow})\right)$, where $n_{u\uparrow}-n_{u\downarrow}=2S^z_u$; the winding of this phase per flux quantum gives the spin quantum Hall response $\sigma^s_{xy}$. For the Kalmeyer-Laughlin state, we expect $\arg\langle W_x\rangle$ to wind continuously by $2\pi$ as $\theta_y$ twists by $2\pi$. This corresponds to the transport of one semion, with $S^z=1/2$, around the $x$ cycle, i.e. a total Chern number $|C|=1$ of the two-state band~\cite{GongZhuSheng2014,Hu_2016,Szasz_2020}. Finally, the minimally entangled states (MES) of the ground-state manifold for a non-contractible cut encode the modular $S$ matrix and thus the quasiparticle statistics~\cite{Zhang2012,Grover2013QSL_Ent,fadon_2026}. For semions, the MES for cuts along $x$ and $y$ satisfy $|\langle\mathrm{MES}^a_y|\mathrm{MES}^b_x\rangle|^2=|S_{ab}|^2=1/2$, which together with unitarity fixes the full $S$ matrix.

\subsection{Topological order of the chiral spin liquid}
We use the hidden fermion determinant ansatz to calculate the two ground states of the $J_1$-$J_\chi$ model inside the CSL phase at $J_\chi/J_1 = 0.4$ on a $9\times6$ torus and probe the systems response under flux insertion. The first ground state is found by standard stochastic reconfiguration (SR) followed by a translational momentum projection. The second requires a ground-state search that penalizes the overlap with the first (Appendix \ref{app:penalty}). Once the momentum sector $K_y$ is identified, we continue training the projected state with standard SR. For odd $N_x$, the two states necessarily carry different $K_y$ (Appendix~\ref{app:lgt}). If both $N_x$ and $N_y$ are even, no momentum is forced to differ. On the $C_6$-symmetric cluster, the two states can instead be distinguished by their rotation eigenvalues.
After obtaining the two ground states we thread a flux by twisting boundary conditions along the $y$ direction,
\begin{align}
S^{+}_{\textbf{r}+\hat{y}L_y} &= e^{i\theta_y}S^{+}_{\textbf{r}}
  \nonumber\\
  S^{-}_{\textbf{r}+\hat{y}L_y} &= e^{-i\theta_y}S^{-}_{\textbf{r}}
  \label{eq:TBC}\\
  S^{z}_{\textbf{r}+\hat{y}L_y} &= S^{z}_{\textbf{r}}
  \nonumber
\end{align}
where $\theta_y$ is the twist angle. To simplify the NQS simulation, we spread the twist uniformly over all bonds by the gauge transformation $H(\theta_y)\to \tilde{H}(\theta_y)=V(\theta_y)\,H(\theta_y)\,V^\dagger(\theta_y)$, i.e., $S^+_j\to e^{i\theta_y y_j/N_y}S^+_j$, with
\begin{equation}
V(\theta_y)=\exp\left(i\frac{\theta_y}{N_y}\sum_j y_j S^z_j\right),\qquad y_j\in\{0,\dots,N_y-1\}.
\label{eq:spreadGauge}
\end{equation}
The transformed Hamiltonian $\tilde{H}(\theta_y)$ is invariant under plain translations, which allows us to keep the momentum projection during the whole twist \ref{app:gauge}. For odd $N_x$ this can separate both ground states at all twist angles, which prevents mixing. Since $V(\theta_y)$ is diagonal in the $S^z$ basis, it can be exactly encoded in the NQS. The states can thus be transformed back to the boundary condition in eq.~\eqref{eq:TBC}, under which $H(\theta_y)=H(\theta_y+2\pi)$ holds .

To obtain the full two state band under flux insertion, we use projected inverse iteration (PII)~\cite{zhang2026,Medvidovi_2026}. At each new twist angle $\theta_{n+1}=\theta_n+\delta\theta$, the target energy is estimated to first order,
\begin{equation}
E(\theta_{n+1}) \approx E(\theta_n)+\delta\theta\left.\frac{dE}{d\theta_y}\right|_{\theta_y=\theta_n},
\end{equation}
and used as the level shift of the inverse iteration. Details of this procedure can be found in~\cite{Medvidovi_2026}.
We use a step size of $\delta\theta=0.05\pi$ and train each angle for $300$ optimization steps. It suffices to sweep both states over $\theta_y\in[0,\pi]$; the rest of the band follows from
\begin{equation}
\psi_{1,2}(\theta_y)=M\,\psi_{2,1}(2\pi-\theta_y),\qquad M=V(2\pi)X,
\end{equation}
where $X=\prod_j\sigma^x_j$ is the global spin flip (see Appendix \ref{app:twist}). For odd $N_x$, where the crossing at $\theta_y=\pi$ is protected by translation symmetry, a single momentum-projected sweep of $\psi_1$ over $\theta_y\in[0,2\pi]$ would yield both levels of the band, including the second ground state $\psi_2(0)=M\psi_1(2\pi)$.

\begin{figure}[t!]
  \centering
    \centering
    \includegraphics{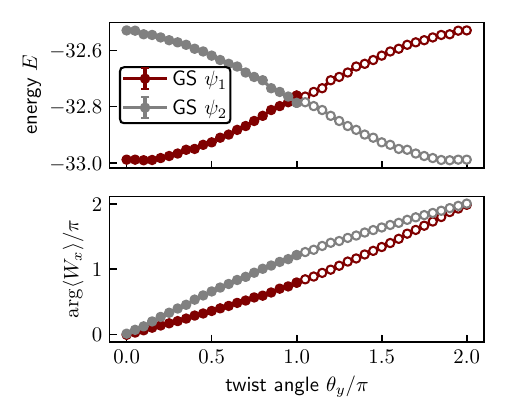}
  \caption{Flux insertion in the $J_1$-$J_\chi$ torus for $L_x \times L_y =9\times6$ and $J_\chi/J_1 = 0.4$. Top: energies of the two variational ground states $\psi_1$ ($K_y=0$) and $\psi_2$ ($K_y=\pi$) versus the twist $\phi_y$. Bottom: phase of $\langle W_x\rangle$, measuring the spin pumped along $x$. Filled symbols are optimized states; open symbols use the symmetry relation to the optimized state $\psi_{1,2}(\phi_y)=M\psi_{2,1}(2\pi-\phi_y)$.}
  \label{fig:csl_flux}
\end{figure}
In Fig. \ref{fig:csl_flux} we show the energy $E$ and the phase of the winding operator $\mathrm{arg}\langle W_x\rangle/\pi$ for a $9 \times 6$ torus. At $\theta = 0$ the two states are split by $\delta E/J_1 \approx 0.46$. The gap closes towards $\theta = \pi$ and is reopened afterwards with both bands exchanged. At $\theta = \pi$ the states are degenerate, as required for odd $L_x$ (see Appendix \ref{app:twist}). Since they carry different momenta, they cross without level repulsion, and the state followed through the crossing ends at $\theta_y = 2\pi$ in the other sector, returning to itself only after $4\pi$. Here, the energy gap scales with the shorter direction $L_y$. Exact calculations on a $6\times 6$ torus in the $\Gamma$ sector (see Appendix \ref{app:BenchmarkED}) show a gap of $\delta E_{6\times6}(\theta = 0)/J_1 \approx 0.501$, and are therefore consistent with the $9 \times 6$ results. 

The pumped spin is shown in the lower panel of Fig. \ref{fig:csl_flux}. Both ground states start at a real $W_x$, $\mathrm{arg}\langle W_x\rangle = 0$ and advance to $0.8\pi$ ($\psi_1$) and $1.2\pi$ ($\psi_2$). The constraint imposed by $M$, $\arg \langle W_x\rangle_1(\pi) = -\arg\langle W_x\rangle_2(\pi) \pmod{2\pi}$, is satisfied to within $0.002 \pi$. We find $\mathrm{arg}\langle W_x\rangle = 1.99 \pi $ along the whole twist to $2\pi$. This corresponds to the spin quantum Hall response $\sigma^s_{xy}=1/2$ of the Kalmeyer-Laughlin state with total many-body Chern number $|C| = 1$~\cite{GongZhuSheng2014,Hu_2016,Szasz_2020}.

\begin{figure}[t!]
  \centering
    \centering
    \includegraphics{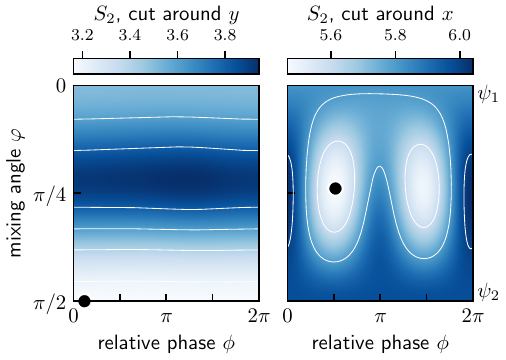}
  \caption{Entanglement landscape of a $9\times6$ torus with $J_\chi/J_1 = 0.4$  as a function of mixing angle $\varphi$ and relative phase $\phi$ at twist angle $\theta_y = 0$. The MES for a cut around $y$ is given by the second ground state $\psi_2$, while it is a superposition of both for a cut around $x$. The black dots are the parameters we identified for the first MES. In both cases the cut is at the middle of the system. The contour lines correspond to the ticks on the color bar.}
  \label{Fig:entropy_landscape}
\end{figure}

For a complete description of the variational state, we need to access the minimally entangled states (MES). To do so, we analyze the parameter landscape of $S_2$ given by the variation of $\varphi$ and $\phi$:
\begin{equation}
    |\mathrm{MES}\rangle = \cos(\varphi) |\psi_1\rangle + e^{i\phi}\sin(\varphi)|\psi_2\rangle.
\end{equation}
We use 91 points in $\varphi \in [0, \pi/2]$ and $\phi \in [0,2\pi)$ runs over 120 points. As each change in $\varphi,\phi$ changes the wave function slightly, a new batch of samples would naively be needed, which becomes computationally expensive. Instead of re-sampling for each $(\varphi,\phi)$ point, we generate $655,360$ samples once from $p(\sigma) = 0.5(|\psi_1(\sigma)|^2/\langle \psi_1| \psi_1\rangle + |\psi_2(\sigma)|^2/\langle \psi_2| \psi_2\rangle)$ and reweigh our observables. This procedure requires calculating $r = \langle\psi_2|\psi_2\rangle/\langle\psi_1|\psi_1\rangle$, which is estimated from 
\begin{equation}
     \frac{1}{N_S}\sum_{\sigma\sim p(\sigma)}  \frac{|\psi_1 (\sigma)|^2}{\langle\psi_1|\psi_1\rangle p(\sigma) } \overset{!}{=} 1.
\end{equation}
For equally sized sample sets from the two ground states, this is equivalent to Bennett's acceptance ratio estimator~\cite{Bennett1976,gao_2026,jeong_2026}. Combining this estimate of the relative normalization with importance reweighting allows us to evaluate the entire $S_2$ landscape from a single pooled sample ensemble (see Appendix \ref{app:landscape}). 
The effective minimally entangled state is then given by
\begin{equation}
        |\mathrm{MES}\rangle = \frac{1}{\sqrt{\langle\psi_1|\psi_1\rangle}} \left(\cos(\varphi) |\psi_1\rangle + e^{i\phi}\sin(\varphi)/\sqrt{r}|\psi_2\rangle \right).
\end{equation}
The potential error introduced by this approximation is discussed in Appendix \ref{app:r-error}. The jackknife method and a comparison of the MES overlap estimated from direct MES samples against overlaps evaluated with samples from $p(\sigma)$ indicate small errors in $r$. Furthermore, exact results on a $6\times 6$ lattice show good agreement with our NQS simulations, shown in Appendix \ref{app:BenchmarkED}.

Fig.~\ref{Fig:entropy_landscape} shows the entanglement landscape, i.e., the R\'enyi-2 entropy of the superposition as a function of the mixing angle $\varphi$ and the relative phase $\phi$, for cuts around $y$ and around $x$. For the cut around $y$, $S_2$ depends only weakly on $\phi$ and is minimal at $\varphi=\pi/2$, i.e., for $\psi_2$ itself, where the relative phase drops out. The second MES for this cut is defined by a mixing angle of $\varphi =0$ and consequently corresponds to the state $\psi_1$. For the cut around $x$, the landscape has two minima, located symmetrically about $\phi=\pi$ and both at equal weight, $\varphi\approx\pi/4$. These are the two MES for the cut around $x$, which corresponds to equal weight superpositions of $\psi_1$ and $\psi_2$.

\begin{figure}[t!]
  \centering
    \centering
    \includegraphics{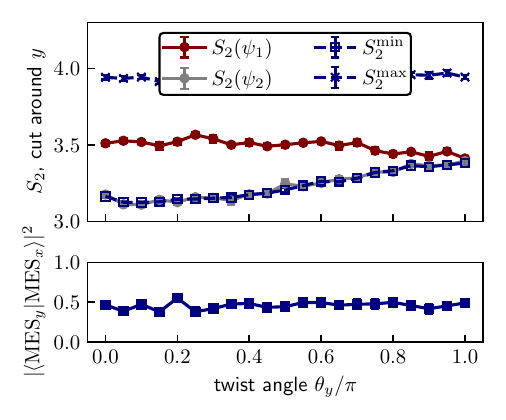}
  \caption{Second R\'enyi entanglement entropy and overlap of the minimally entangled state as a function of the twist angle on a $9\times6$ torus at $J_\chi/J_1 =  0.4$. Top: entanglement entropies of the variational ground states $|\psi_1\rangle$ and $|\psi_2\rangle$ for a cut around $y$. The minimum $S^\mathrm{min}_2$ and maximally $S^\mathrm{max}_2$ entangled superposition of $| \psi_1 \rangle $ and $|\psi_2 \rangle $ are shown in blue. Bottom: Squared overlap of the MES $|\mathrm{MES}_y \rangle$ and $ |\mathrm{MES}_x \rangle $ for a cut around $y$ and $x$, respectively. The squared overlap of $1/2$ corresponds to quasi particle semion statistics. Error bars are jackknife estimates. Where not visible, they are smaller than the symbols.}
  \label{Fig:entropy_mes}
\end{figure}

In Fig.~\ref{Fig:entropy_mes}, we show the second R\'enyi entropy and the MES overlap between $x$ and $y$ cut as a function of the twist angle. The entropy gap $S_2(\psi_1)-S_2(\psi_2)$ closes as we move towards $\theta_y = \pi$.  This shows that the $|\mathrm{MES}_y \rangle$ for a cut around $y$ is already fully given by $|\psi_2\rangle$ for the full twist $\theta_y\in [0,\pi]$. The second MES corresponds to the state $|\psi_1\rangle$ over the full twist range. The MES overlap between $x$ and $y$ cut is approximately $0.5$ for all twist angles, which is a clear signature of semionic statistics and agrees with the expected behavior~\cite{GongZhuSheng2014,Hu_2016,Szasz_2020}.

\section{Conclusion} 
We have introduced Gutzwiller projected hidden fermion determinant states (G-HFDS) as variational wave functions for quantum spin liquid models. 

We analyzed the performance of the Gutzwiller projected HFDS on the paradigmatic $J_1$-$J_2$ Heisenberg model. On a $4\times4$ square lattice the G-HFDS matches the variational energies of the vision transformer (ViT) with about half the number of parameters and shows that it struggles less with the nontrivial sign structure, resulting in a lower infidelity. At random initialization, it exhibits entanglement scaling consistent with a volume-law, rendering it a promising approach for highly entangled states. After optimization, the G-HFDS reproduces the entanglement spectrum of the exact ground state with almost uniform accuracy down to its low-weight tail. Finally, we analyzed the quantum geometric tensor and found that its eigenvalue spectrum of the G-HFDS is less affected by sampling noise than that of the ViT. To quantify this, we introduced a step quality measure. The optimal regularization of the G-HFDS is independent of the number of samples, whereas the vision transformer requires stronger regularization when the quantum geometric tensor is estimated from fewer samples. In the typical regime $N_\mathrm{params} \gg N_s$, the G-HFDS can therefore work with a considerably smaller regularization than the vision transformer.

In the triangular-lattice $J_1$-$J_\chi$ model, we calculated both quasi degenerate ground states on a $9\times6$ torus and applied twisted boundary conditions to obtain the full energy band. Under flux insertion the states exchange and the pumped spin winds by $2\pi$ ($\sigma^s_{xy}=1/2$, $|C|=1$). We calculated the full entanglement landscape for arbitrary superpositions on a fine grid and identified the minimally entangled states (MES). The squared overlap of the MES for cuts along the two directions of the torus is $\simeq 1/2$, which identifies the semionic statistics of this system. To evaluate the $\sim 10^4$ superpositions, we used a single pooled set of samples of the two ground states. This requires a relative normalization of the two networks, which we obtained from Bennett's acceptance ratio (BAR) estimator. We estimated the error of the relative normalization in two independent ways, and both estimates agree, with relative errors of at most about one percent. To our knowledge, this is the first application of BAR to neural quantum states on a lattice, which opens the door to more general applications of this approach.

Furthermore, our architecture is well suited to explore phase transitions between different magnetic phases in frustrated spin systems, such as the phase boundary between antiferromagnets and quantum spin liquids, which are believed to host particularly interesting quantum critical points. 
In the context of Kitaev-type spin liquids, a simple application of our work would be to consider Gutzwiller projected Pfaffians~\cite{Lange2026}. 
Similarly, G-HFDS provide a natural description of gapless and gapped bosonic quantum Hall states, making it a natural starting point to explore gapless states, such as anyon-superfluids~\cite{Laughlin1988}. \\

\textit{Note added.} While finalizing our manuscript, we became aware of recent related work \cite{shen2026bonddimensionneuralbackflow,viteritti2026neuralnetworkbackflowresonatingvalence}.

\section*{Acknowledgments} 
We gratefully acknowledge funding by the Deutsche Forschungsgemeinschaft (DFG, German Research Foundation) under Germany's Excellence Strategy -- EXC-2111 -- 390814868 % MCQST
and under Grant No. 572787055 (FWF QNNECT). % QNNECT
This project has received funding by the European Union (ERC, Starting Grant QuaQuaMA, Grant No. 101217531) % ERC
and by LMUexcellent, funded by the Federal Ministry of Education and Research (BMBF) and the Free State of Bavaria under the Excellence Strategy of the Federal Government and the L\"ander. The authors thank the Gauss Centre for Supercomputing e.V. (GCS) for providing computing time on the Supercomputer JUPITER at the Jülich Supercomputing Centre via the John von Neumann Institute for Computing. JUPITER is supported by the EuroHPC JU and GCS through funding by the European Commission, the German Federal Ministry of Research, Technology and Space, and the Ministry of Culture and Science of the State of North Rhine-Westphalia. A.V. and C.K. are supported by the
Simons Collaboration on Ultra-Quantum Matter, which
is a grant from the Simons Foundation (651440, A.V.) and A.V. acknowledges funding from NSF DMR-2220703. This research is funded in part by the Gordon and Betty Moore Foundation through Grant GBMF14251 to the American Chemical Society for the ACS-Moore Postdoctoral Bridge Award in Quantum Materials to support the work of C.K.. H. L. acknowledges support from the Flatiron Institute. The Flatiron Institute is a
division of the Simons Foundation.

\newpage
\bibliography{references.bib}
\widetext

\newpage
\pagebreak
\appendix

\section{Technical details: Twisted boundary conditions}
To investigate the spin models, we apply twisted boundary conditions along the $y$-direction.
In the following, we comment on details that were used in the main text.

\subsection{The large gauge transformation shifts \texorpdfstring{$K_y$}{Ky} by \texorpdfstring{$\pi N_x$}{pi Nx}}

\label{app:lgt}
In the seam gauge, $\theta_y$ and $\theta_y+2\pi$ describe the same Hamiltonian. In the spread gauge, the two are related by the gauge transformation
\begin{equation}
\tilde{H}(\theta_y+2\pi)=V(2\pi)\,\tilde{H}(\theta_y)\,V^\dagger(2\pi),\qquad
V(2\pi)=\exp\left(\frac{2\pi i}{N_y}\sum_j y_jS^z_j\right),
\label{eq:LGT}
\end{equation}
which maps each eigenstate of $\tilde{H}(\theta_y)$ onto an eigenstate of $\tilde{H}(\theta_y+2\pi)$ with the same energy, but can shift its momentum $K_y$. Translating by one row, $T_yS^z_jT_y^\dagger=S^z_{j+\hat y}$, lowers the $y$ coordinate in the exponent of $V(2\pi)$ by one on every row except the last one, whose spins move to the row $R$ with $y_j=0$, where it raises it by $N_y-1$. Therefore
\begin{equation}
T_y\,V(2\pi)\,T_y^\dagger=e^{-2\pi iS^z_{\mathrm{tot}}/N_y}\,e^{2\pi i\sum_{j\in R}S^z_j}\,V(2\pi),\qquad T_x\,V(2\pi)\,T_x^\dagger=V(2\pi).
\end{equation}
The first factor is one at $S^z_{\rm tot}=0$. For spin $1/2$, $e^{2\pi iS^z_j}=-1$ on every site, so the second factor equals $(-1)^{N_x}$, and $T_y\,V(2\pi)=(-1)^{N_x}\,V(2\pi)\,T_y$. If $T_y|\psi\rangle=e^{iK_y}|\psi\rangle$, then the momentum of $V(2\pi)|\psi\rangle$ is shifted by:
\begin{equation}
\Delta K_y=\pi N_x \pmod{2\pi},\qquad \Delta K_x=0.
\label{eq:Kshift}
\end{equation}

\subsection{Momentum projection to separate ground states}
\label{app:gauge}
In the spread gauge of Eq.~\eqref{eq:spreadGauge}, every $S^+_iS^-_j$ with displacement $\Delta y_{ij}$ along $y$ carries the phase $e^{i\theta_y\Delta y_{ij}/N_y}$, in both the Heisenberg and the chiral term, so that $\tilde{H}(\theta_y)$ commutes with $T_y$. We project the G-HFDS with $P_\pm=(1\pm T_y^{N_y/2})/2$, which fixes $e^{iK_yN_y/2}=\pm1$, and label the two resulting classes by $K_y=0$ and $K_y=\pi$. As shown in the previous subsection \ref{app:lgt}, an odd number of sites $N_x$ in $x$ direction forces a shift $\Delta K_y = \pi N_x$. Our specific projection can distinguish this momentum shift only if $N_y/2$ is odd itself. Note that a similar procedure can be done for even $N_y/2$, when adjusting the projection.

\subsection{Twist reversal and momentum sectors}\label{app:twist}
By Eq.~\eqref{eq:LGT}, the spectrum is $2\pi$-periodic, but the large gauge transformation $V(2\pi)$ does not commute with translations.
The global spin flip $X=\prod_j\sigma^x_j$ maps $S^\pm_j\to S^\mp_j$ and $S^z_j\to-S^z_j$. Therefore the twist phases are complex conjugated, which is equivalent to $X\tilde H(\theta_y)\,X=\tilde H(-\theta_y)$. In addition, $X\,V(2\pi)\,X=V^\dagger(2\pi)$, so the combination $M=V(2\pi)\;X$ obeys
\begin{equation}
M\,\tilde H(\theta_y)\,M^\dagger=\tilde H(2\pi-\theta_y),\qquad T_y\,M=(-1)^{N_x}M\,T_y,\qquad M^2=1 ;
\end{equation}
in the seam gauge, $M$ reduces to the spin flip $X$. $M$ maps an eigenstate of $\tilde H(2\pi-\theta_y)$ with momentum $K_y$ onto an eigenstate of $\tilde H(\theta_y)$ with the same energy and momentum $K_y+\pi N_x$. For odd $N_x$, the spectrum of the $K_y=0$ class at $2\pi-\theta_y$ thus coincides with that of the $K_y=\pi$ class at $\theta_y$. Since $\tilde H(\theta_y)$ does not mix the two classes, $\psi_1$ and $\psi_2$ remain the lowest states of their classes along the whole twist, and
\begin{equation}
\psi_{1,2}(\theta_y)=M\,\psi_{2,1}(2\pi-\theta_y)
\label{eq:mirror}
\end{equation}
up to a phase.

\subsection{Second ground state}\label{app:penalty}
The first ground state $\psi_1$ is obtained by minimizing the energy with SR. For the second one, we add a penalty on the overlap with $\psi_1$~\cite{Choo2018,Higgott2019} and minimize
\begin{equation}
E_\mu[\psi]=\frac{\langle\psi|H|\psi\rangle}{\langle\psi|\psi\rangle}+\mu\,\frac{|\langle\psi_1|\psi\rangle|^2}{\langle\psi|\psi\rangle\langle\psi_1|\psi_1\rangle},
\label{eq:penalty}
\end{equation}
Once $E_\mu$ has converged, we determine the $K_y$ class of the resulting state from its weights in the two classes, project it onto the dominant one, and continue with plain SR at $\mu=0$. For odd $N_x$, $\psi_1$ and $\psi_2$ then lie in different classes and are orthogonal by construction. The penalty thus only serves to locate the second state and does not bias the final one.

\section{Numerical validation: Twisted boundary conditions}
In the following, we show a benchmark on a $6\times6$ lattice, discuss the efficient evaluation of the R\'enyi entropy landscape, and  comment on the estimation of the error in $r = \langle \psi_2|\psi_2\rangle/\langle \psi_1|\psi_1\rangle$.

\subsection{Benchmark on a \texorpdfstring{$6\times 6$}{6x6} lattice}
\label{app:BenchmarkED}
To estimate the accuracy of our approach, we benchmark the G-HFDS against ED for a $6\times6$ $J_1$-$J_\chi$ model at $J_\chi/J_1 = 0.4$. To do so, we evaluate observables shown in the main text, which includes the energy $E$, the phase of the winding operator $\arg(W_x)$, the entanglement entropy, and the MES overlap. All observables show very good agreement with ED. Note that on a $6\times 6$ lattice, both ground states are in the $\Gamma$ sector. The only way to separate both ground states is using rotational symmetry, which only holds at twist angle $\theta = 0$. Therefore this system is solely trained by using the excited state techniques defined in \ref{app:penalty}.

\begin{figure}[t!]
  \centering
    \centering
    \includegraphics{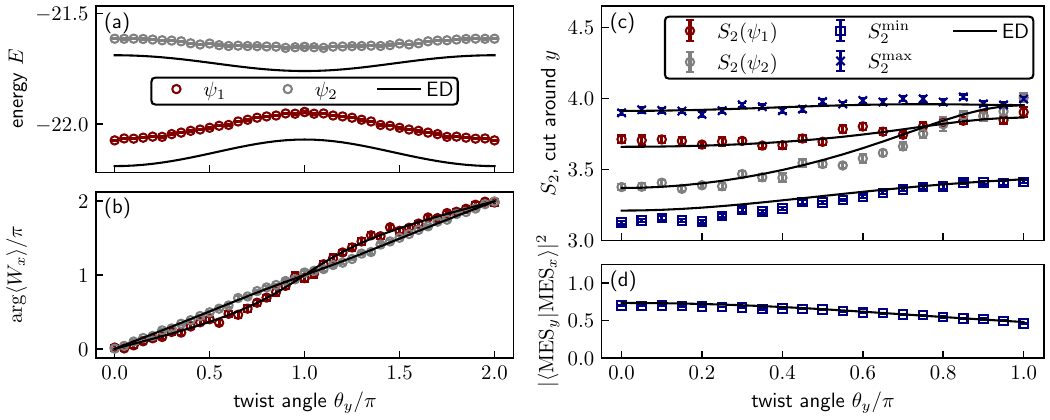}
  \caption{Benchmark of the G-HFDS on a $6\times6$ torus of the $J_1$-$J_\chi$ system at $J_\chi/J_1 = 0.4$. (a) shows the Energy, across the whole sweep. (b) displays the phase of the Winding operator, which goes from $0$ to $2\pi$. (c) are entanglement measurements, and the corresponding minimum $S^2_\mathrm{min}$ and maximum $S^2_\mathrm{max}$ of the superposition of $\psi_1$ and $\psi_2$. (d) shows the MES overlap across the whole sweep.}
  \label{AppFig:ed6x6}
\end{figure}

We obtain the lower band $\psi_1$ by following the ground state from $\theta_y=0$ to $\pi$ in steps of $0.05\pi$. The second ground state $\psi_2$ at $\theta_y=0$ is solely trained with a penalty on the overlap with $\psi_1$ (compare with \ref{app:penalty}). The twist procedure then uses the same penalty, as a symmetry projection is not possible. At each twist, $\psi_2$ is then the lowest state of $H+\mu\,|\psi_1\rangle\langle\psi_1|$ with $\mu=1$. In Fig.~\ref{AppFig:ed6x6} we compare the ground states with the two lowest ED states $|E_0\rangle$ and $|E_1\rangle$ of the zero-momentum sector.

In Fig.~\ref{AppFig:ed6x6} (a), we show the energy bands for the whole twist range. The relative energy error is $(3.4\text{–}5.6)\times10^{-3}$ for both states. The gap $E(\psi_2)-E(\psi_1)$ agrees approximately with ED over the whole sweep. Since both states have the same momentum, each state returns to itself after a $2\pi$ twist, unlike the level crossing on $9\times6$. The values for $\theta_y>\pi$ follow from the twist-reversal symmetry $M$, a spin flip combined with a large gauge transformation, which maps $H(\theta_y)$ to $H(2\pi-\theta_y)$. On $6\times6$, $M$ maps each state onto itself $\psi_1(\theta_y) = M \psi_1(2\pi -\theta_y)$.
For both states, the phase of $\langle W_x\rangle$ winds by $2\pi$ over the full cycle ($1.98\pi$ and $2.00\pi$), which agrees well with ED [Fig.~\ref{AppFig:ed6x6}(b)]. On $6\times6$ a single sign decides this winding. $\langle W_x\rangle$ is real at $\theta_y=0$ and, because $M$ is a symmetry there, also at $\theta_y=\pi$. The second half of the cycle retraces the first, so the total winding is $2\arg\langle W_x\rangle(\pi)$.
Fig.~\ref{AppFig:ed6x6}(c) shows the R\'enyi-2 entropy for the equal bipartition into two cylinders whose boundaries wrap around $y$. It is plotted for $\psi_1$, for $\psi_2$, and as the minimum $S^{\rm min}_2$ and maximum $S^{\rm max}_2$ over all superpositions. The minimum defines $\mathrm{MES}_y$. At small twist angles, we obtain a lower entropy band from $\psi_2$ and a higher one from $\psi_1$. Around $\theta_y \approx 0.8\pi$ we observe a crossing, which leads to a fusion of $\psi_2$ and the maximally entangled state at $\theta_y = \pi$. The overall agreement with exact diagonalization is very good.

The MES overlap agrees with ED within $0.04$ at all twists [Fig.~\ref{AppFig:ed6x6}(d)], e.g.\ $0.703(5)$ versus $0.736$ at $\theta_y=0$ and $0.462(7)$ versus $0.482$ at $\theta_y=\pi$. Its deviation from the semion value $1/2$ at small twist is therefore a finite-size property of the exact states on the $6\times6$ torus, not an error of the variational states. 

In the following, we want to discuss the accuracy of the entanglement landscape of 
\begin{equation}
    |\mathrm{MES}\rangle = \cos(\varphi) |\psi_1\rangle + e^{i\phi}\sin(\varphi)/\sqrt{r}|\psi_2\rangle,
\end{equation}
where we tune the mixing angle $\varphi$ from $[0,\pi/2]$ and the relative phase  $\phi$ from $[0,2\pi]$. Note that this comparison is only possible due to the relative normalization $r = \langle\psi_2|\psi_2\rangle/\langle\psi_1|\psi_1\rangle$.

\begin{figure}[t!]
  \centering
    \centering
    \includegraphics{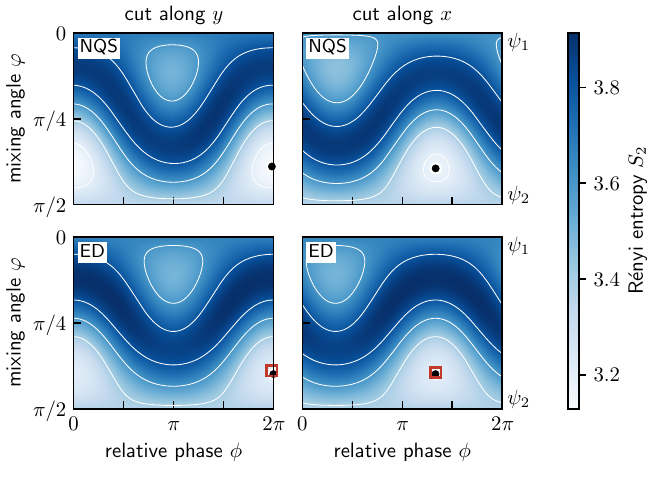}
  \caption{Entanglement landscape of a $6\times6$ torus with $J_\chi/J_1 = 0.4$  as a function of mixing angle $\varphi$ and relative phase $\phi$ at twist angle $\theta_y = 0$. The upper row shows the NQS results and can be compared to the exact diagonalization results in the lower row. The landscapes match very well, and the mixing angle and the relative phase of the MES are in perfect agreement. The contour lines correspond to the respective color bar ticks. The red square in the ED plot corresponds to the respective NQS result. }
  \label{AppFig:entropy_landscape}
\end{figure}

Fig.~\ref{AppFig:entropy_landscape} shows the full function $S_2(\varphi,\phi)$ at $\theta_y=0$ for both cuts. The NQS maps reproduce the ED maps, with root mean square differences $\sqrt{\frac{1}{N_\varphi N_\phi}\sum_{\varphi ,\phi} [S_2^{\rm NQS} -S_2^{\rm ED} ]^2}$ of $0.05$ (cut along $y$) and $0.03$ (cut along $x$). For each cut, the NQS and the ED MES lie at the same position within $0.02\pi$ in both $\varphi$ and $\phi$. The two cuts have their MES at the same mixing angle $\varphi\approx0.39\pi$ but at different relative phases, $\phi\approx0$ and $\phi\approx4\pi/3$, which gives the overlap $0.70$ of Fig.~\ref{AppFig:ed6x6}(d). Each map has a second, shallower minimum at the state orthogonal to the MES, the second MES of the same cut, about $0.3$ higher in both NQS and ED.

\subsection{Entanglement landscape from a single set of samples}
\label{app:landscape}
To identify the minimally entangled states (MES)~\cite{Zhang2012}, we need the R\'enyi-2 entropy $S_2$ of every state in the span of the two variational ground states $\psi_1$ and $\psi_2$. We obtain this entire landscape from the samples of $\psi_1$ and $\psi_2$, where no explicit sampling from the final superposition is needed.

Let $Z_i=\langle\psi_i|\psi_i\rangle$, $\Psi_i=\psi_i/\sqrt{Z_i}$ and $\Phi_c=c_1\Psi_1+c_2\Psi_2$. For a bipartition of the torus into two cylinders $A$ and $B$, the swap trick~\cite{Hastings2010} gives
\begin{equation}
  e^{-S_2(\Phi_c)}
  =\frac{\sum_{\sigma,\sigma'}\,\Phi_c(\sigma)\,\Phi_c(\sigma')\,\Phi_c^*(t)\,\Phi_c^*(t')}{\langle\Phi_c|\Phi_c\rangle^2},
  \label{eq:swap}
\end{equation}
where the configurations $(t,t') = ([\sigma'_A,\sigma_B],[\sigma_A,\sigma'_B])$ follow from $(\sigma,\sigma')$ by exchanging their parts in $A$. Because $\Phi_c$ is linear in $c$, numerator and denominator are polynomials in $c$:
\begin{equation}
\begin{aligned}
  e^{-S_2(\Phi_c)}&=\frac{\sum_{ijkl}T_{ijkl}\,c_ic_jc_k^*c_l^*}{(c^\dagger Gc)^2},\\
  T_{ijkl}&=\sum_{s,s'}\Psi_i(s)\Psi_j(s')\Psi_k^*(t)\Psi_l^*(t'),
\end{aligned}
  \label{eq:quartic}
\end{equation}
with the Gram matrix $G_{ij}=\langle\Psi_i|\Psi_j\rangle$. The sixteen numbers $T_{ijkl}$ of a cut and the Gram matrix thus
fix $S_2$ on the entire ground-state space.

We estimate $T$ and $G$ by importance sampling from the mixture $p(\sigma)=\frac12\big(|\Psi_1(\sigma)|^2+|\Psi_2(\sigma)|^2\big)$, which is the distribution of the pooled samples when both networks contribute equally many:
\begin{equation}
\begin{aligned}
  T_{ijkl}&=\mathbb E_{\sigma,\sigma'\sim p}\!\left[\frac{\Psi_i(\sigma)\Psi_j(\sigma')\Psi_k^*(t)\Psi_l^*(t')}{p(\sigma)\,p(\sigma')}\right],\\
  G_{ij}&=\mathbb E_{\sigma\sim p}\!\left[\frac{\Psi_i^*(\sigma)\Psi_j(\sigma)}{p(\sigma)}\right].
\end{aligned}
  \label{eq:is}
\end{equation}
However, one has to be careful with the estimation of $T_{ijkl}$, as $p\otimes p = \frac{1}{4}P_1(\sigma)P_1(\sigma') + \frac{1}{4}P_1(\sigma)P_2(\sigma')  + \frac{1}{4}P_2(\sigma)P_1(\sigma') + \frac{1}{4}P_2(\sigma)P_2(\sigma') $ ($P_i(\sigma) = |\Psi_i(\sigma)|^2$) gives a pair structure that has to be respected. Therefore, the total batch of pairs $(\sigma,\sigma')$ is given by samples from $[(P_1,P_1),(P_1,P_2),(P_2,P_1),(P_2,P_2)]$ in equal parts.

The absolute normalization of the networks cancels in Eqs.~\eqref{eq:quartic} and~\eqref{eq:is}, but the relative normalization $r=Z_2/Z_1$ does not, because the pooled samples follow $\frac12(|\psi_1|^2/Z_1+|\psi_2|^2/Z_2)$. We estimate $r$ from the same pooled samples with Bennett's acceptance ratio~\cite{Bennett1976}, i.e., we solve
\begin{equation}
\frac{1}{N_s}\sum_{\sigma\sim p(\sigma)}\frac{2\,|\psi_1(\sigma)|^2}{|\psi_1(\sigma)|^2+|\psi_2(\sigma)|^2/r}=1 .
  \label{eq:bar}
\end{equation}
where the sum runs over all $N$ pooled samples of both networks. A relative phase between the networks only shifts the phase $\phi$ of the coefficients below and does not matter.

\subsection{Accuracy of the relative normalization}
\label{app:r-error}

The relative normalization is a potential source for error. In the following, we show two independent ways to estimate the relative error $\epsilon$, $\hat r=r(1+\varepsilon)$ and show that the error introduced by this is small.
\begin{figure}[t!]
  \centering
    \centering
    \includegraphics{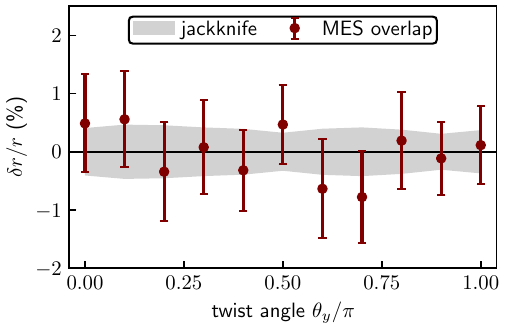}
  \caption{Error estimation of the bridge value $r = \langle\psi_2|\psi_2\rangle/\langle\psi_1|\psi_1\rangle$ over the full twist range. The shaded region shows the estimation by using a set of a 32-block jackknife. The data points, are estimations from a comparison in the MES overlaps. Here, a from $p(\sigma)$ sampled overlap is compared to a directly from the MES sampled overlap.}
  \label{AppFig:r-error}
\end{figure}
A standard first test is to use the jackknife errors that we obtain when evaluating Eq.~\eqref{eq:bar}. Leaving each of the 32 chain blocks out once gives the jackknife error of $\hat r$, which we use to calculate $\varepsilon = \delta r/r$. On $9\times6$ it is $0.31$--$0.47\%$ across the twist (gray band in Fig.~\ref{AppFig:r-error}).

The jackknife cannot detect a bias of $\hat r$, for example one caused by configurations that the chains rarely visit. To get a second independent error measure, we use the MES overlap. For each cut we build the MES found above as an explicit wave function, $\Phi_c=c_1\psi_1+c_2\psi_2/\sqrt{\hat r}$, and sample it with its own 64 Markov chains ($20\times4096$ samples). The overlap of the two MES as built is then measured without any reweighting,
\begin{equation}
  O_{\rm dir}=\frac{|\langle \Phi_c^y|\Phi_c^x\rangle|^2}{\langle\Phi_c^y|\Phi_c^y\rangle\langle\Phi_c^x|\Phi_c^x\rangle}
  \approx\mathbb E_{|\Phi_c^y|^2}\!\left[\frac{\Phi_c^x}{\Phi_c^y}\right]\mathbb E_{|\Phi_c^x|^2}\!\left[\frac{\Phi_c^y}{\Phi_c^x}\right],
\end{equation}
The reweighted estimate $O_{\rm rew}$ of the same overlap:
\begin{equation}
O_{\rm rew}
=\frac{\Big|\frac{1}{N_s}\sum_{\sigma\sim p}\Phi_c^{y*}(\sigma)\,\Phi_c^x(\sigma)/p(\sigma)\Big|^2}
      {\frac{1}{N_s}\sum_{\sigma\sim p}|\Phi_c^y(\sigma)|^2/p(\sigma)\;\cdot\;\frac{1}{N_s}\sum_{\sigma\sim p}|\Phi_c^x(\sigma)|^2/p(\sigma)}
=\frac{|c_y^\dagger G\,c_x|^2}{(c_y^\dagger G\,c_y)\,(c_x^\dagger G\,c_x)},
\qquad  G_{ij}=\frac{1}{N_s}\sum_{\sigma\sim p}\frac{\Psi_i^*(\sigma)\Psi_j(\sigma)}{p(\sigma)}.
  \label{eq:overlap}
\end{equation}
assumes that $\psi_2/\sqrt{\hat rZ_1}$ is normalized, whereas its norm is $(1+\varepsilon)^{-1/2}$. To first order,
\begin{equation}
  \varepsilon=\frac{O_{\rm dir}-O_{\rm rew}}{\partial O/\partial\varepsilon},
\end{equation}
where $\partial O/\partial\varepsilon$ is the change of Eq.~\eqref{eq:overlap} at fixed coefficients under $G\to DGD$, with $D=\operatorname{diag}\big(1,(1+\varepsilon)^{-1/2}\big)$. The derivative $\partial O/\partial\varepsilon$ is then calculated numerically.  On $9\times6$, $\partial O/\partial\varepsilon=-0.22$ to $-0.26$. The statistical errors of $O_{\rm dir}$ and $O_{\rm rew}$ at fixed coefficients are $0.0015$-$0.0020$ and $0.0005$-$0.0009$. This resolves
$\varepsilon$ to $0.6$-$0.85\%$ per twist, which is shown in Fig.~\ref{AppFig:r-error}. An $\varepsilon$ of zero is in all cases within error bars. Both the statistical error (jackknife) and the $\varepsilon = \delta r/r$ calculation via MES overlap agree in their error approximation. We expect that an error of $|\varepsilon| \lesssim 1\%$ does not affect the results significantly.

\section{Training setup and hyperparameters}
In table \ref{tableAPP} we show the training parameters used for our results in the main text.
\begin{table}[htbp]
  \centering
\begin{tabular}{llllcccc}
    \toprule
    & & NN structure & $n\_\mathrm{iteration}$ & $n\_\mathrm{samples}$ & lr & seeds & lattice\_size\\
    \midrule
    \multirow{2}{*}{Fig.~2,4} & G-HFDS & layers1 hidd2 feat32 & 20000 & 1024 & 0.02 & 3 & $4\times4$ \\
                            & ViT  & layers2 d20 heads5 patch2 & 20000 & 1024 & 0.0075  & 3 & $4\times4$\\
    \midrule
    \multirow{2}{*}{Fig.~3} & G-HFDS & layers1 hidd4 feat57 & - & 1048576 & - & 10 & $10\times10$\\
                            & ViT  & layers1 d60 heads10 patch2 & - & 1048576$^\dagger$ & - & 10 & $10\times10$ \\
    \midrule
    \midrule
\multirow{2}{*}{Fig.~5} & G-HFDS & layers1 hidd4 feat19 & 1000 & 1024 & 0.02 & 1 & $6\times6$\\
    & ViT  & layers2 d24 heads6 patch2 & 1000 & 1024 & 0.0075 & 1 & $6\times6$\\
    \midrule
    \multirow{1}{*}{Fig.~6,7,8} & G-HFDS & layers1 hidd16 feat128 & 300 & 16384 & 0.1 & 1 & $9\times6$ \\
    \bottomrule
  \end{tabular}
  \caption{Hyperparameters used for the simulations shown in figures of the main text. The values of Fig.~6,7,8 refer to the twist sweep. For the initial ground state search at zero twist we used $8000$ epochs of plain stochastic reconfiguration (SR) with $4096$ samples. Thereafter we projected the state onto the momentum sector it favored ($K_y = 0$ and $K_y = \pi$) and trained for another $3000$ steps, followed by $1000$ steps with $16384$ samples. \\$^\dagger$For $\sigma^2 = 10$, five of the ten ViT seeds were rerun with 8388608 samples for the square partitions.}
  \label{tableAPP}
\end{table}

\end{document}